\documentclass[aps,pra,reprint,superscriptaddress,amsmath,amssymb]{revtex4-2}
\usepackage[T1]{fontenc}
\usepackage{lmodern}
\usepackage{tikz}
\usepackage[hidelinks,pdfencoding=auto]{hyperref}
\hypersetup{pdftitle={Uniform quantum recurrence under spectral approximation},
  pdfauthor={Zhi-Rong Deng}}
\newcommand{\ee}{\varepsilon}
\newcommand{\hb}{\hbar}
\newcommand{\trc}{t_{\mathrm r}}
\newcommand{\haus}{d_{\mathrm H}}
\newcommand{\dist}{\operatorname{dist}}
\newcommand{\conv}{\operatorname{conv}}
\newcommand{\TT}{\mathbb T}
\newcommand{\ZZ}{\mathbb Z}

\newcommand{\tor}[1]{\lVert #1\rVert_{\TT}}
\newcommand{\ceil}[1]{\left\lceil #1\right\rceil}
\newcommand{\pf}{\textit{Proof.}\ }
\newcommand{\qedmark}{\unskip\nobreak\hfill\(\square\)}
\newtheorem{theorem}{Theorem}
\newtheorem{corollary}{Corollary}
\newtheorem{lemma}{Lemma}
\begin{document}
\title{Uniform quantum recurrence under spectral approximation}
\author{Zhi-Rong Deng}
\email[Corresponding author: ]{dengzhr2024@lzu.edu.cn}
\affiliation{Key Laboratory for Quantum Theory and Applications of MoE,
  Lanzhou University, Lanzhou 730000, China}
\affiliation{Lanzhou Center for Theoretical Physics, Key Laboratory of
  Theoretical Physics of Gansu Province, Lanzhou University, Lanzhou 730000, China}
\affiliation{Institute of Theoretical Physics and Research Center of Gravitation,
  Lanzhou University, Lanzhou 730000, China}
\date{December 5, 2026}
\begin{abstract}
How soon can all states of a quantum system return to their initial states
if its energy spectrum must approximate a prescribed set? We construct
bounded Hamiltonians with purely singular continuous spectrum that approximate
any compact target of positive bandwidth within an energy tolerance \(\rho\).
At fixed trace-distance tolerance \(\ee\), their first uniform return after
an excursion occurs within \(O(\hb/\rho)\). For a full band, any spectrum
that contains both edges and has actual Hausdorff error \(\delta>0\) obeys
\(\trc\delta\geq\hb(\pi-\arcsin\ee)\). Purely singular continuous
spectra attain this bound at arbitrarily small \(\delta\) when the seed
is chosen for the prescribed \(\ee\). For a fixed factorial seed repeated
across the band, we determine the leading coefficient of the first return
time and bound the additive error independently of the number of cells.
A target consisting of two separated narrow bands admits arbitrarily
accurate approximants with bounded return time.
\end{abstract}
\maketitle

\section{Introduction}

The quantum recurrence theorem of Bocchieri and Loinger establishes return
arbitrarily close to an initial state under discrete-spectrum
conditions~\cite{Bocchieri}. Requiring a single time at which \emph{all}
states return changes the problem. Wallace distinguished the two quantifiers
and proved uniform recurrence in finite dimension~\cite{Wallace}. Gupta and
Short required at least one state to leave the prescribed neighborhood
before counting a return. They bounded the time
to simultaneous return in terms of the number of distinct energies, and
constructed finite spectra with long return times~\cite{Gupta}. In a
state-resolved formulation, Kotowski and Oszmaniec bounded the recurrence
time using the exit time and obtained estimates for typical Hamiltonians
and initial states~\cite{Kotowski}.

A finite list of energies has a finite set of phase differences to align.
An infinite compact spectrum poses a different problem, even within a
fixed energy window. Equally spaced energies can all rephase at one time,
whereas an interval of energies contains a pair of opposite phases at
every sufficiently late time. Between these examples lie perfect sets of
zero Lebesgue measure. Harmonic analysis supplies sets on which a sequence
of integer multiples converges uniformly to zero modulo one (Dirichlet
sets)~\cite{Barbieri}. The same mechanism appears in the uniform rigidity
of multiplication operators, where certain powers converge to the identity
in operator norm~\cite{Costakis}. A distinct connection between recurrence
and singular spectral measures arises in discrete-time dynamics with a
projective return measurement at every step~\cite{Grunbaum}. Here the
system evolves unitarily throughout, and return is tested at a common time.

We ask how an energy-resolution constraint limits that time. The constraint
is on the \emph{support} of the energy spectrum. We prescribe a compact
target \(F\), allow Hausdorff error \(\rho\), and construct a Hamiltonian
on which the return time is measured. The construction separates the phase
spread inside each small energy cell from the relative phase between cells.
For a full target band, a necessary empty interval in the spectrum gives a
converse bound. For a periodic arrangement of identical spectral copies we
also determine how much earlier a continuous-time return can occur than
the first return sampled at integer multiples of the cell period. Finally
we give a seed adapted to a specified accuracy that attains the full-band
lower bound exactly.

\section{Uniform return and the spectrum of phases}
\label{sec:geometry}

Let \(H\) be bounded and self-adjoint, with spectrum \(S\), and write
\(U(t)=\exp(-itH/\hb)\). The worst-case displacement at time \(t\) is
\begin{equation}
 D_S(t)=\sup_{\varrho}\tfrac12
 \|U(t)\varrho U(t)^\dagger-\varrho\|_1 ,
 \label{eq:displacement}
\end{equation}
where the supremum ranges over density operators. Throughout,
\(0<\ee<1\). Following Definition~2 of Ref.~\cite{Gupta}, a nontrivial
uniform return occurs at \(t>0\) if \(D_S(t)\leq\ee\) and some
\(0<s<t\) satisfies \(D_S(s)>\ee\). We denote the first such time by
\(\trc(S,\ee)\), taking \(+\infty\) if there is none. A scalar shift of
\(H\) preserves this quantity. We use the energy origin to set
\(\min S=0\), and write \(W=\max S>0\).

\begin{lemma}\label{lem:arc}
All states return within \(\ee\) at a specified time \(t\) precisely when
\(P(t)=\{e^{-itE/\hb}:E\in S\}\) lies in a closed arc of angular width
\(2\arcsin\ee\).
\end{lemma}
\pf Convexity of the trace norm reduces the supremum in
Eq.~\eqref{eq:displacement} to pure states. Their displacement equals
\(\sqrt{1-|\langle\psi,U(t)\psi\rangle|^2}\). By the spectral theorem each
overlap is an average of points of \(P(t)\). Conversely, take any finite
convex combination with weights \(p_j\) at distinct energies \(E_j\).
Disjoint neighborhoods of the \(E_j\) have nonzero, mutually orthogonal
spectral projections. From each range choose a unit vector \(\psi_j\)
and set \(\psi=\sum_j\sqrt{p_j}\psi_j\). As the neighborhoods shrink,
the overlap approaches the specified combination. Thus, with
\(A(t)=\overline{\conv}P(t)\),
\begin{equation}
 D_S(t)=\sqrt{1-\dist(0,A(t))^2}.
 \label{eq:hull}
\end{equation}
This convex geometry also occurs in finite-dimensional unitary
discrimination~\cite{Acin}. For \(c=\sqrt{1-\ee^2}>0\), the distance to
\(A(t)\) is at least \(c\) precisely when a rotation puts \(A(t)\)
in \(\operatorname{Re}z\geq c\). The supporting line through the nearest
point gives the forward implication. The intersection of this half-plane
with the unit circle subtends \(2\arccos c=2\arcsin\ee\).\qedmark

The two band edges determine the whole first excursion. Up to
\(t_*=\pi\hb/W\) the phases lie on an arc of width \(Wt/\hb\) with
both ends occupied. The closest point of their convex hull to the origin
is the midpoint of the chord joining those ends. Hence
\begin{equation}
 D_S(t)=\sin\!\bigl(Wt/(2\hb)\bigr),\qquad 0\leq t\leq t_* .
 \label{eq:early}
\end{equation}
In particular \(D_S(t_*)=1\) as a supremum, including when the edge
energies have no eigenvectors. The strict earlier excursion is therefore
automatic for any later \(t\) with \(D_S(t)\leq\ee\).
Boundedness of \(H\) gives norm continuity of \(U(t)\) and hence
continuity of \(D_S(t)\), so the first such later time exists whenever
there is a return.

\section{A lower bound from an empty energy interval}
\label{sec:lower}

For a compact spectrum \(S\subset[0,W]\) containing both edges, define
\begin{equation}
 \delta(S)=\max_{x\in[0,W]}\dist(x,S).
 \label{eq:radius}
\end{equation}
This equals the Hausdorff distance to the full band. If it is positive,
\(2\delta(S)\) is the width of the largest open gap in \(S\).

Alhambra, Anshu, and Wilming~\cite{Alhambra} used periodic energy windows
to study the revival of a specified initial state. Their Eqs.~(4)--(8)
in the preprint define the windows and bound the state's total probability
outside them. Energies carrying little weight in that state can lie between
the windows. At a uniform return, Lemma~\ref{lem:arc} confines the entire
spectrum to a common family of windows. The interval between two consecutive
windows then gives a lower bound on the width of a spectral gap whenever
the band edges occupy different windows.

\begin{theorem}\label{thm:lower}
For every such \(S\) with \(\delta(S)>0\),
\begin{equation}
 \trc(S,\ee)\,\delta(S)\ \geq\ \hb(\pi-\arcsin\ee).
 \label{eq:universal}
\end{equation}
For \(S=[0,W]\), \(\trc(S,\ee)=+\infty\).
\end{theorem}
\pf Put \(\theta=\arcsin\ee\), and suppose that \(t\) is a nontrivial
return time. By Eq.~\eqref{eq:early}, \(Wt/\hb>\pi\).
In the unwrapped phase coordinate \(Et/\hb\), Lemma~\ref{lem:arc} places
the spectrum inside a union of intervals
\[
 [b+2\pi k,\,b+2\pi k+2\theta],\qquad k\in\ZZ ,
\]
for some \(b\in\mathbb R\). The points \(0\) and \(Wt/\hb\) must lie in
different intervals since \(2\theta<\pi\). Between them lies at least
one entire open gap of length \(2\pi-2\theta\). In energy units this is
an empty interval of width \((2\pi-2\theta)\hb/t\) inside the target band.
Its midpoint has distance at least \((\pi-\theta)\hb/t\) from \(S\),
which proves Eq.~\eqref{eq:universal}. If \(S=[0,W]\), there is no room
for any such gap.\qedmark

One can also inspect the single energy \(E_*=\pi\hb/t\). At a return
\(E_*\in[0,W]\), so an actual energy lies within \(\delta(S)\) of it.
The corresponding phase is within \(t\delta(S)/\hb\) radians of \(-1\).
An arc of width \(2\theta\) containing the zero-energy phase \(1\)
stays at least \(\pi-2\theta\) radians away from \(-1\).
This gives the weaker estimate \(\trc\delta(S)\geq2\hb\arccos\ee\).
Tracking the whole excluded arc produces the larger coefficient in
Eq.~\eqref{eq:universal}.

The coefficient in Eq.~\eqref{eq:universal} is optimal over the stated
class. For \(S=\{0,W\}\), \(\delta(S)=W/2\) and
\(D_S(t)=|\sin(Wt/(2\hb))|\). Its first return after the excursion
occurs at \(t=2\hb(\pi-\theta)/W\), the exact two-level return time
given by Gupta and Short [Eq.~(19) of Ref.~\cite{Gupta}]. Substitution of
\(\delta(S)=W/2\) gives equality in Eq.~\eqref{eq:universal} and establishes
optimality for the class that includes point spectra.
Corollary~\ref{cor:attain} gives equality within the purely singular
continuous class as well.

\section{Constructing a recurrent spectral approximant}
\label{sec:construction}

\subsection{A singular continuous seed}
In a dimensionless energy coordinate, let
\begin{align}
 C&=\left\{\sum_{k=2}^{\infty} b_k/k!:
                       b_k\in\{0,1\}\right\},&
 K&=C\cup(1-C).
 \label{eq:seed}
\end{align}
The reflection supplies conjugate phases at integer sampling times and
ensures \(0,1\in K\). The choice of factorials makes all terms up to
order \(n\) integers after multiplication by \(n!\). The remainder is
bounded by
\begin{equation}
 r_n=n!\sum_{k>n}\frac1{k!}
   =\sum_{j\geq1}\frac1{(n+1)\cdots(n+j)}<\frac1n .
 \label{eq:tail}
\end{equation}
The last estimate follows by comparison with \(\sum_{j\geq1}(n+1)^{-j}\).
Such tail estimates underlie Dirichlet sets built from divisible
denominators (Lemma~4.1 of Ref.~\cite{Barbieri}).

Take the \(b_k\) independently with probabilities \(1/2,1/2\). The
series defines a continuous map of the compact digit space onto \(C\).
Two sequences first differing at \(k\) have different sums because their
remaining tails differ by less than \(1/k!\). Each prefix through \(n\)
has mass \(2^{-(n-1)}\), so each point has mass zero. Every neighborhood
of a point in \(C\) contains all sums with a sufficiently long common
prefix and has positive mass. The \(2^{n-1}\) prefix intervals have total
length at most \(2^{n-1}r_n/n!\to0\). Mixing this law equally with its
reflection thus gives an atomless probability \(\mu\) with support \(K\)
of zero Lebesgue measure. Multiplication by \(x\) on \(L^2(K,\mu)\) has
spectrum \(K\). Every vector spectral measure is of the form
\(|\psi|^2\,d\mu\), so this operator has purely singular continuous spectrum.

Measure phase in turns and set
\begin{equation}
 \alpha=\frac{\arcsin\ee}{\pi},\qquad
 \beta=\frac{\alpha}{2},\qquad
 \tor{y}=\min_{\ell\in\ZZ}|y-\ell|.
 \label{eq:tolerances}
\end{equation}
Define \(M_\ee\) as the least positive integer \(m\) for which
\(\{mx\bmod 1:x\in K\}\) fits in a closed arc of length \(\alpha\)
on \(\TT=\mathbb R/\ZZ\). To see that this integer exists, take
\(n=\ceil{1/\beta}\). All residuals for \(n!C\) lie in \([0,r_n]\)
and reflection changes their signs modulo one. In particular
\(M_\ee\leq n!\). We will need two exact seed constants, computed in
Appendix~\ref{app:seed}. With \(p=\ceil{1/\beta}-1\),
\begin{align}
 M_\ee&=\begin{cases}
       p!,& r_p\leq\beta,\\
       p\,p!,& r_p>\beta ,
       \end{cases} \label{eq:index}\\
 d_K&=\max_{x\in[0,1]}\dist(x,K)
     =\tfrac12(17/6-\mathrm e). \label{eq:dk}
\end{align}
Here \(\mathrm e=\exp(1)\). The first quantity sets a common return time,
while the second converts the cell width into the actual full-band error.

\subsection{An upper bound for every compact target}
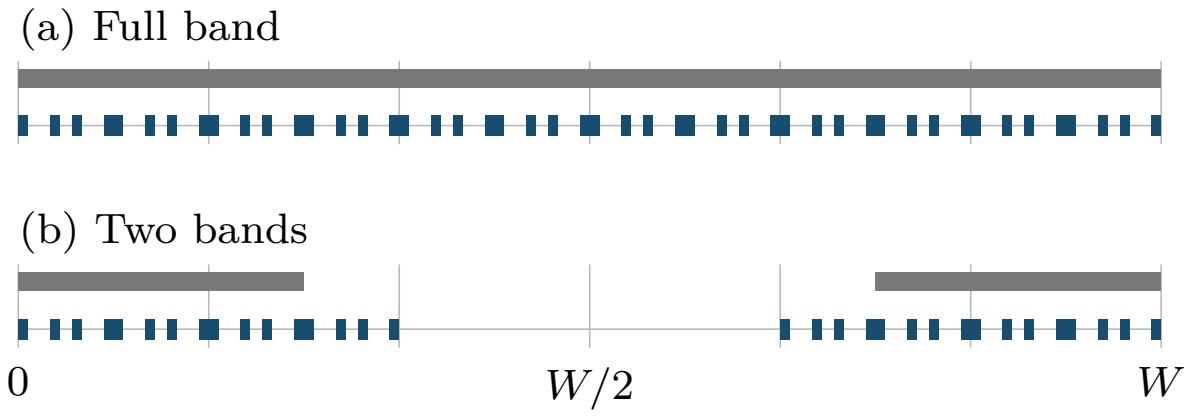
\begin{figure}[tb]
\centering
\begin{tikzpicture}[x=1.26cm,y=.68cm,font=\footnotesize]
 \definecolor{seedblue}{rgb}{.09,.30,.43}
 \foreach \yy/\lab in {2.94/{(a) Full band},.96/{(b) Two bands}}{
    \node[anchor=west,inner sep=0pt] at (0,\yy) {\lab};}
 \foreach \yy in {2.00,.02}{
    \foreach \j in {0,...,6} \draw[gray!55,line width=.3pt]
       (\j,\yy-.18)--(\j,\yy+.63);
    \draw[gray!55,line width=.3pt] (0,\yy)--(6,\yy);}
 \fill[black!52] (0,2.37) rectangle (6,2.55);
 \fill[black!52] (0,.39) rectangle (1.5,.57);
 \fill[black!52] (4.5,.39) rectangle (6,.57);
 \def\seedrow#1#2{\foreach \j in {#2}{
    \foreach \aa in {0,1} \foreach \bb in {0,1}{
      \pgfmathsetmacro{\leftx}{\aa/2+\bb/6}
      \pgfmathsetmacro{\tailx}{exp(1)-8/3}
      \fill[seedblue] (\j+\leftx,#1-.10) rectangle
                            (\j+\leftx+\tailx,#1+.10);
      \fill[seedblue] (\j+1-\leftx-\tailx,#1-.10) rectangle
                            (\j+1-\leftx,#1+.10);}}}
 \seedrow{2.00}{0,...,5}
 \seedrow{.02}{0,1,4,5}
 \node[anchor=north] at (0,-.18) {\(0\)};
 \node[anchor=north] at (3,-.18) {\(W/2\)};
 \node[anchor=north] at (6,-.18) {\(W\)};
\end{tikzpicture}
\caption{Spectral approximation with six equal cells. The upper bar in
each panel is the target \(F\), and the lower row shows the retained copies of
\(K\). Each copy is drawn using the enclosing intervals obtained by fixing
\(b_2,b_3\) and retaining the full tail bound in Eq.~\eqref{eq:tail}.
The target in (b) is \([0,W/4]\cup[3W/4,W]\).}
\label{fig:cells}
\end{figure}

Let \(F\) be nonempty and compact with bandwidth \(W>0\), translated
so that its extremes are \(0,W\). For any positive integer \(N\) set
\(h=W/N\), \(I_j=[jh,(j+1)h]\), and retain precisely the cells that
meet the target:
\begin{align}
 J&=\{j\in\{0,\ldots,N-1\}:I_j\cap F\ne\varnothing\},\nonumber\\
 S_{N,F}&=\bigcup_{j\in J}h(j+K).
 \label{eq:cells}
\end{align}
Place an affine image of \(\mu\) in each selected cell and mix these
measures with strictly positive weights summing to one. The mixture is
atomless, has support \(S_{N,F}\), and is carried on a finite union of null
sets. The corresponding energy multiplication operator has purely singular
continuous spectrum. Figure~\ref{fig:cells} shows how the same seed is
used for two different targets.

\begin{theorem}\label{thm:upper}
Writing \(\Delta_{N,F}=\haus(S_{N,F},F)\), one has
\begin{equation}
 \Delta_{N,F}\leq h,\qquad
 \trc(S_{N,F},\ee)\leq \frac{2\pi\hb}{h}M_\ee .
 \label{eq:general}
\end{equation}
\end{theorem}
\pf The Hausdorff distance is the maximum of the two directed distances
\(\sup_{x\in F}\dist(x,S_{N,F})\) and
\(\sup_{y\in S_{N,F}}\dist(y,F)\). The first is at most \(hd_K\) because
each \(x\) belongs to a retained cell. The second is at most \(h\) because
each selected cell contains a point of \(F\). At \(t=2\pi\hb M_\ee/h\),
the phase of \(E=h(j+x)\), \(x\in K\), is
\begin{equation}
 e^{-itE/\hb}=e^{-2\pi iM_\ee j}e^{-2\pi iM_\ee x}
               =e^{-2\pi iM_\ee x}.
 \label{eq:cancel}
\end{equation}
Thus every copy occupies the same arc. Both edge cells are selected, and
\(0,W\in S_{N,F}\). At the earlier \(t_*=\pi\hb/W\),
Eq.~\eqref{eq:early} gives the requisite excursion.\qedmark

For a single copy of width \(W\), the construction gives
\(\trc(E_0+WK,\ee)\leq2\pi\hb M_\ee/W\) for any energy offset \(E_0\).
For a prescribed tolerance \(0<\rho\leq W\), take \(N=\ceil{W/\rho}\).
Equation~\eqref{eq:general} then gives
\begin{equation}
 \Delta_{N,F}\leq\rho,\qquad
 \trc(S_{N,F},\ee)\leq
 2\pi\hb M_\ee\left(\frac1\rho+\frac1W\right).
 \label{eq:tolerance}
\end{equation}
Together with Theorem~\ref{thm:lower} for the target \([0,W]\), this
establishes the worst-case order \(1/\rho\) at fixed \(W,\ee\) for
approximants confined to the target bandwidth and containing its endpoints.

Individual targets can behave differently. Take
\(F=[0,a]\cup[W-a,W]\) with \(0<a<\beta W\). Once \(a+h\leq\beta W\),
every point of \(S_{N,F}\) lies within \(a+h\) of either \(0\) or \(W\).
At \(2\pi\hb/W\) its phase is within \(\beta\) turns of the common edge
phase, giving a return after the excursion at \(\pi\hb/W\). Consequently
\(\Delta_{N,F}\to0\) while \(\trc(S_{N,F},\ee)\leq2\pi\hb/W\).
An open gap in the target itself can accommodate the excluded phases.

\section{The leading coefficient for a full grid}
\label{sec:sharp}

\subsection{One factorial seed for all return accuracies}

Take \(F=[0,W]\), so every cell is occupied, and abbreviate
\(S_N=S_{N,F}\). Within each cell the maximum distance to its copy of \(K\)
is \(hd_K\). Since both endpoints of each cell belong to the copy, points
of adjacent cells cannot shorten this distance. Thus the actual error and
the constructed return time are
\begin{equation}
 \delta_N=hd_K,\qquad
 B_N=\frac{2\pi\hb}{h}M_\ee
    =\frac{2\pi\hb d_KM_\ee}{\delta_N}.
 \label{eq:band}
\end{equation}
In continuous time one can approach the return arc shortly before
\(B_N\). The cell endpoints bound this time advance. The interiors of
two neighboring copies identify which integer periods are admissible.

\begin{theorem}\label{thm:sharp}
For \(N\geq2\) the first nontrivial uniform return of the full grid satisfies
\begin{equation}
 0\leq B_N-\trc(S_N,\ee)
      \leq\frac{2\hb\arcsin\ee}{W}.
 \label{eq:sharp}
\end{equation}
\end{theorem}
\pf Let \(t\) be any nontrivial return and \(u=ht/(2\pi\hb)\).
Lemma~\ref{lem:arc} allows all phases, measured in turns with a common
choice of sign, to be lifted to a single real interval \(I\) of length
\(\alpha<1/2\). The dimensionless spectrum \(S_N/h\) contains
\(0,1,\ldots,N\). Let \(y_j\in I\) be the lift of \(ju\bmod 1\).
Each difference \(y_{j+1}-y_j\) is congruent to \(u\) and has magnitude
at most \(\alpha\). This representative is unique, so all the differences
equal \(v=u-m\) for the nearest integer \(m\). Summing gives
\begin{equation}
 N|u-m|=|y_N-y_0|\leq\alpha .
 \label{eq:lock}
\end{equation}
If \(m=0\), then \(t\leq 2\hb\arcsin\ee/W<t_*\), contrary to
Eq.~\eqref{eq:early}. Thus \(m\geq1\).

For each \(x\in K\), both \(x\) and \(x+1\) belong to \(S_N/h\).
If \(z\in I\) lifts \(ux\), the lift of \(u(x+1)\) is \(z+v\) by the
same uniqueness argument. As \(0\leq1-x\leq1\), the interval \(I\)
also contains their interpolant \(z+(1-x)v\). Modulo one,
\begin{equation}
 z+(1-x)v\equiv ux+(1-x)v=mx+v .
\end{equation}
Hence all \(mx\bmod 1\) lie in the translated arc \(I-v\). By definition
\(m\geq M_\ee\), and Eq.~\eqref{eq:lock} gives
\(u\geq M_\ee-\alpha/N\). Multiplying by \(2\pi\hb/h\) and using
\(Nh=W\) yields the upper bound on the advance in Eq.~\eqref{eq:sharp}.
The lower bound follows from Eq.~\eqref{eq:general}.\qedmark

At fixed \(W,\ee\), Eqs.~\eqref{eq:band} and~\eqref{eq:sharp} imply
\begin{equation}
 \lim_{N\to\infty}\delta_N\,\trc(S_N,\ee)
        =2\pi\hb d_K M_\ee .
 \label{eq:limit}
\end{equation}
At fixed \(N\geq2\), the relative advance is at most
\(\alpha/(NM_\ee)\), which also vanishes as \(\ee\downarrow0\).
For example, at \(\ee=1/2\), \(\beta=1/12\), \(p=11\), and the first
term alone in \(r_{11}\) equals \(1/12\). Thus \(M_{1/2}=11\cdot11!\),
while the time advance is at most \(\pi\hb/(3W)\), independently of \(N\).

\subsection{Attainment at a prescribed return accuracy}
If the seed may depend on \(\ee\), Eq.~\eqref{eq:universal} suggests
placing the largest spectral gap exactly across the excluded phase arc.
In one cell, the allowed phases at \(t=2\pi\hb/h\) correspond to the
two edge intervals \([0,\beta]\) and \([1-\beta,1]\) in units of \(h\).
Each can carry an affine copy of the singular continuous seed.

\begin{corollary}\label{cor:attain}
Fix \(W>0\) and \(0<\ee<1\). Set
\(K_\ee=\beta K\cup(1-\beta K)\) and
\(\widetilde S_N=\bigcup_{j=0}^{N-1}h(j+K_\ee)\), \(h=W/N\).
For every \(N\geq1\) this spectrum admits a purely singular continuous
realization, and its actual error and first return obey
\begin{align}
 \delta(\widetilde S_N)&=\tfrac h2(1-2\beta),\qquad
 \trc(\widetilde S_N,\ee)=2\pi\hb/h,\nonumber\\
 \delta(\widetilde S_N)\,\trc(\widetilde S_N,\ee)
      &=\hb(\pi-\arcsin\ee).
 \label{eq:attain}
\end{align}
\end{corollary}
\pf Each copy contains the endpoints of its supporting interval. The
central open gap has width \(1-2\beta\) in normalized units. Any other
gap of the seed has width at most \(\beta<1-2\beta\), and no gap
crosses a cell boundary. This proves the error formula. Positive
mixtures of the affine images of \(\mu\) give the spectral realization.
At \(2\pi\hb/h\) all phases lie within \(\beta\) turns of unity.
The edges give an earlier excursion at \(\pi\hb/W\). Finally,
Eq.~\eqref{eq:universal} with the actual error just computed excludes
any earlier return, since \(2\pi\beta=\arcsin\ee\).\qedmark

Thus at fixed \(W,\ee\) the optimal coefficient is attained along a
sequence with \(\delta\to0\). Equation~\eqref{eq:limit} answers the
different question of what a single specified seed achieves over the
whole range of accuracies.

\section{Discussion}
Energy resolution and state-return accuracy play different physical roles.
For a full target band, the largest unresolved gap limits how soon the
evolving phases can fit inside the return arc after their first excursion.
At any fixed \(\ee\), improving spectral resolution therefore delays
the first uniform return. For the replicated factorial spectrum, the grid
spacing fixes the time unit and an integer return of the internal
spectrum fixes the coefficient. Arbitrary translations or independent cell
widths can destroy this exact synchronization. Appendix~\ref{app:affine}
gives sufficient upper bounds for finite affine families in that setting.

All support comparisons here use the Hausdorff metric. They impose no
condition on how a given initial state weights nearby energies. This
distinction permits purely singular continuous approximants even when the
target is an interval. The universal lower bound, the uniform construction
over compact targets, and the leading coefficient for one full-grid family
concern different optimizations. Choosing a seed for a single accuracy
achieves equality in the gap bound, whereas keeping the factorial seed
fixed leaves a measurable dependence on its first integer return index.

\begin{acknowledgments}
OpenAI Codex assisted with the literature search, manuscript preparation,
and mathematical development of the empty-interval bound and its
attaining construction in Secs.~\ref{sec:lower} and~\ref{sec:sharp}.
\end{acknowledgments}
\section*{Data availability}
All results follow from the analytical constructions and proofs in this
article. The illustration is generated from Eq.~\eqref{eq:seed}.

\appendix
\section{Exact constants for the factorial seed}
\label{app:seed}

\subsection{The first integer return}
At integer \(m\), the phase set contains \(1\) and is closed under complex
conjugation. The convex hull contains \(\operatorname{Re}z\) for every
phase \(z\), as well as the whole segment joining \(\operatorname{Re}z\)
to \(1\). If any real part is below \(\cos(2\pi\beta)>0\), that segment
comes closer to zero than the threshold in Eq.~\eqref{eq:hull}. The
converse follows from the half-plane criterion. Admissibility of \(m\)
is therefore equivalent to
\begin{equation}
 \sup_{x\in C}\tor{mx}\leq\beta .
 \label{eq:tor}
\end{equation}
Reflection then gives the identical bound on \(K\).

Since \(1/k!\in C\), Eq.~\eqref{eq:tor} requires
\(\tor{m/k!}\leq\beta\). With \(p=\ceil{1/\beta}-1\) we have
\(p\geq4\) and \(1/(p+1)\leq\beta<1/p\). Starting from \(1!\mid m\),
suppose \((k-1)!\mid m\) but \(k!\nmid m\). Then the nonintegral
fraction \(m/k!\) has distance at least \(1/k\) to an integer.
For \(2\leq k\leq p\) this contradicts \(1/k>\beta\). It follows that
\(p!\mid m\). At \(m=p!\), the residual occupies a subset of \([0,r_p]\)
containing the upper endpoint (all later digits one). As \(r_p<1/p\leq
1/4\), \(p!\) qualifies exactly when \(r_p\leq\beta\).

Suppose \(r_p>\beta\). For \(m=l\,p!\), \(2\leq l\leq p-1\), the digit
\(x=1/(p+1)!\) gives \(\tor{mx}\geq 2/(p+1)>1/p>\beta\).
At \(m=p\,p!\) the leading residual and the tail satisfy
\begin{align}
 mx&\equiv-\frac{b_{p+1}}{p+1}+y\pmod{1},\nonumber\\
 0&\leq y\leq\frac{p}{p+1}r_{p+1}<\frac1{p+1}\leq\beta .
\end{align}
For either value of \(b_{p+1}\), the residual has magnitude at most
\(\beta\). This proves Eq.~\eqref{eq:index}, including equality at the
threshold \(r_p=\beta\).

\subsection{The covering radius}
After removal of the \(k=2\) digit, the tail has width
\(A=\sum_{k\geq3}1/k!=\mathrm e-5/2\). The four tail copies in \(K\)
have convex hulls
\[
 [0,A],\quad [1/2-A,1/2],\quad
 [1/2,1/2+A],\quad [1-A,1].
\]
Within each copy, fixing a prefix and varying the next digit \(k\geq3\)
leaves a gap \(g_k=1/k!-\sum_{j>k}1/j!\). These exhaust the internal
gaps since the enclosing intervals shrink to points.
The gaps decrease with \(k\), as
\(g_k-g_{k+1}=1/k!-2/(k+1)!>0\).
The largest internal gap is \(g_3=17/6-\mathrm e\). The largest gap
between the four hulls is \(1/2-2A<g_3\) since \(\mathrm e>8/3\).
Half of \(g_3\) gives Eq.~\eqref{eq:dk}.

\section{Bounds for finite affine families}
\label{app:affine}

For completeness, consider unions of \(a_iK+b_j\) with \(1\leq i\leq u\),
\(1\leq j\leq s\). All shifts are real, all scales are nonzero, and only
finitely many copies occur. Positive mixtures of the pushforward seed
measures again realize purely singular continuous spectrum. The estimates
also hold for subfamilies, counting only scales and shifts actually used.
We use the following simultaneous approximation fact. For \(r\) real
numbers \(\xi_\ell\) and an integer \(Q\geq2\), there is a
\(1\leq q\leq Q^r\) with every \(\tor{q\xi_\ell}\leq1/Q\). Among the
first \(Q^r+1\) multiples, including zero, two lie in the same cube of
the partition of \([0,1)^r\) of mesh \(1/Q\). Their difference gives \(q\).
For \(r=0\) use \(q=1\).

\subsection{Commensurate scales and arbitrary shifts}
Write \(a_i=g m_i\), where \(g>0\) and \(m_i\in\ZZ\). Put
\(A=\max_i|m_i|\), \(Q=\ceil{2/\beta}\),
\(\gamma=\beta/(2A Q^{s-1})\), and \(\zeta=\sin(2\pi\gamma)\). Then
\begin{equation}
 \trc(S,\ee)\leq (2\pi\hb/g)\,Q^{s-1} M_\zeta .
\end{equation}
Indeed, \(L=M_\zeta\) gives \(\tor{Lx}\leq\gamma\) on \(K\) by
Eq.~\eqref{eq:tor}, since \(\arcsin\zeta=2\pi\gamma\). Apply the
simultaneous estimate to \(L(b_j-b_1)/g\) for \(j>1\).
At \(t=2\pi\hb qL/g\), the residual phase in turns after removal of the
common shift has distance to an integer at most
\(|m_i|q\gamma+1/Q\leq\beta\). A branch of width \(gA\) has opposite
endpoint phases at the earlier time \(\pi\hb/(gA)\).

\subsection{An alternative seed for arbitrary scales}
Use denominators \(D_2=2\), \(D_{n+1}=D_n^{\,n+1}\), and define
\(C_*=\{\sum_{k\geq2} b_k/D_k:b_k\in\{0,1\}\}\),
\(K_*=C_*\cup(1-C_*)\). The tail is less than
\(2/D_{n+1}<1/D_n\). Distinct digit strings have distinct sums, while
the total length of the \(2^{n-1}\) prefix intervals tends to zero.
The construction of Sec.~\ref{sec:construction} therefore supplies an
atomless measure of full support on \(K_*\subset[0,1]\). Divisibility and
reflection give
\begin{equation}
 \sup_{x\in K_*}\tor{D_nx}\leq2D_n/D_{n+1}=2D_n^{-n}.
\end{equation}
For copies of \(K_*\) let \(\Lambda=\max_i|a_i|\),
\(A_i=a_i/\Lambda\), \(B_j=(b_j-b_1)/\Lambda\), and \(r=u+s-1\).
Put \(Q_n=\ceil{2(D_n+1)/\beta}\) and choose the first \(n\geq2\)
with \(2(Q_n^r+1)D_n^{-n}\leq\beta/2\). Such an \(n\) exists because
\(r\) is fixed and \(Q_n=O(D_n)\). The resulting bound is
\begin{equation}
 \trc(S_*,\ee)\leq(2\pi\hb/\Lambda)D_nQ_n^r .
\end{equation}
Apply simultaneous approximation to all \(A_i\) and to \(D_n B_j\) for
\(j>1\). It gives integers \(q\leq Q_n^r\) and \(p_i\) such that
\(|q A_i-p_i|\leq1/Q_n\), \(|p_i|\leq Q_n^r+1\), and
\(\tor{qD_nB_j}\leq1/Q_n\). At \(t=2\pi\hb qD_n/\Lambda\),
the residual on each branch is bounded by
\begin{equation}
 \tor{qD_n(A_i x+B_j)}
 \leq 2(Q_n^r+1)D_n^{-n}+(D_n+1)/Q_n
 \leq\beta .
\end{equation}
Opposite endpoints of a branch of width \(\Lambda\) again give the
earlier excursion. Both affine estimates guarantee return at some time.
The additive estimate in Theorem~\ref{thm:sharp} uses consecutive grid cells.

\bibliography{references}
\end{document}